\documentclass[prb,aps, twocolumn, amsmath,amssymb,superscriptaddress]{revtex4}
\usepackage{graphicx} 
\usepackage{float}
\usepackage{amsmath}
\usepackage{amssymb}
\usepackage{amsfonts}
\usepackage{bm}
\usepackage{euscript}
\usepackage{enumerate}
\usepackage{hhline}
\usepackage{pslatex}
\usepackage{tabularx}
\usepackage[usenames,dvipsnames]{xcolor}

\usepackage[colorlinks,linkcolor=red,anchorcolor=blue,citecolor=blue]{hyperref}

\makeatletter
\renewcommand{\@biblabel}[1]{#1. }
\renewcommand{\@dotsep}{500}
\renewcommand{\@pnumwidth}{0em}
\renewcommand{\l@figure}[2]{
\@dottedtocline{1}{1.5em}{2em}{Figure #1}{}\vspace{15pt}}

\begin{document}

\title{Semiconductor Lattice Quantum Electrodynamics with Topological Emitter-Photon Bound States} 

\author{Jiantao Ma}
\thanks{These authors contributed equally to this work.}
\affiliation{State Key Laboratory of Optoelectronic Materials and Technologies, School of Physics, School of Electronics and Information Technology, Sun Yat-sen University, Guangzhou, 510275, China.}

\author{Dong Liu}
\thanks{These authors contributed equally to this work.}
\affiliation{State Key Laboratory of Optoelectronic Materials and Technologies, School of Physics, School of Electronics and Information Technology, Sun Yat-sen University, Guangzhou, 510275, China.}

\author{Shunfa Liu}
\thanks{liushf35@mail.sysu.edu.cn}
\affiliation{State Key Laboratory of Optoelectronic Materials and Technologies, School of Physics, School of Electronics and Information Technology, Sun Yat-sen University, Guangzhou, 510275, China.}

\author{Hanqing Liu}
\affiliation{State Key Laboratory of Optoelectronic Materials and Devices, Institute of Semiconductors, Chinese Academy of Sciences, Beijing, 100083, China.}
\affiliation{Center of Materials Science and Optoelectronics Engineering, University of Chinese Academy of Sciences, Beijing, 100049, China.}
\affiliation{Hefei National Laboratory, Hefei, 230088, China.}

\author{Sihao Su}
\affiliation{State Key Laboratory of Optoelectronic Materials and Devices, Institute of Semiconductors, Chinese Academy of Sciences, Beijing, 100083, China.}
\affiliation{Center of Materials Science and Optoelectronics Engineering, University of Chinese Academy of Sciences, Beijing, 100049, China.}
\affiliation{Hefei National Laboratory, Hefei, 230088, China.}

\author{Shizhuo Tan}
\affiliation{State Key Laboratory of Optoelectronic Materials and Devices, Institute of Semiconductors, Chinese Academy of Sciences, Beijing, 100083, China.}
\affiliation{Center of Materials Science and Optoelectronics Engineering, University of Chinese Academy of Sciences, Beijing, 100049, China.}
\affiliation{Hefei National Laboratory, Hefei, 230088, China.}

\author{Xiangbin Su}
\affiliation{State Key Laboratory of Optoelectronic Materials and Devices, Institute of Semiconductors, Chinese Academy of Sciences, Beijing, 100083, China.}
\affiliation{Center of Materials Science and Optoelectronics Engineering, University of Chinese Academy of Sciences, Beijing, 100049, China.}
\affiliation{Hefei National Laboratory, Hefei, 230088, China.}

\author{Haiqiao Ni}
\affiliation{State Key Laboratory of Optoelectronic Materials and Devices, Institute of Semiconductors, Chinese Academy of Sciences, Beijing, 100083, China.}
\affiliation{Center of Materials Science and Optoelectronics Engineering, University of Chinese Academy of Sciences, Beijing, 100049, China.}
\affiliation{Hefei National Laboratory, Hefei, 230088, China.}

\author{Wenjing Liu} 
\affiliation{State Key Laboratory for Artificial Microstructure and Mesoscopic Physics and Frontiers Science Center for Nano-optoelectronics, School of Physics, Peking University, Beijing, 100871, China.}
\affiliation{Collaborative Innovation Center of Extreme Optics, Shanxi University, Taiyuan, 030006, China.}
\affiliation{Peking University Yangtze Delta Institute of Optoelectronics, Nantong, Jiangsu, 226010, China.}

\author{Ying Yu}
\affiliation{State Key Laboratory of Optoelectronic Materials and Technologies, School of Physics, School of Electronics and Information Technology, Sun Yat-sen University, Guangzhou, 510275, China.}

\author{Zhichuan Niu}
\thanks{zcniu@semi.ac.cn}
\affiliation{State Key Laboratory of Optoelectronic Materials and Devices, Institute of Semiconductors, Chinese Academy of Sciences, Beijing, 100083, China.}
\affiliation{Center of Materials Science and Optoelectronics Engineering, University of Chinese Academy of Sciences, Beijing, 100049, China.}
\affiliation{Hefei National Laboratory, Hefei, 230088, China.}

\author{Youling Chen}
\thanks{ylchen@semi.ac.cn}
\affiliation{State Key Laboratory of Optoelectronic Materials and Devices, Institute of Semiconductors, Chinese Academy of Sciences, Beijing, 100083, China.}

\author{{Jin Liu}}
\thanks{liujin23@mail.sysu.edu.cn}
\affiliation{State Key Laboratory of Optoelectronic Materials and Technologies, School of Physics, School of Electronics and Information Technology, Sun Yat-sen University, Guangzhou, 510275, China.}
\affiliation{Quantum Science Center of Guangdong–Hong Kong–Macao Greater Bay Area, Shenzhen, 518105, China.}

\begin{abstract}
\noindent \textbf{In semiconductor cavity quantum electrodynamics, single quantum dots are coupled to monolithic microcavities, enabling essential developments in modern quantum technologies, such as high-performance quantum light sources and highly efficient spin-photon interfaces. When scaling from a single resonator to multiple coupled resonators, the photonic band structures and their topologies provide additional degrees of freedom to tailor light-emitter interactions and light-mediated emitter-emitter couplings, moving into the so-called lattice quantum electrodynamics regime. In this work, we report the experimental realization of a semiconductor lattice quantum electrodynamics platform consisting of epitaxial quantum dots coupled to micropillar arrays. By deterministically coupling a single semiconductor quantum dot to a one-dimensional Su–Schrieffer–Heeger micropillar lattice, we have realized unconventional photon-emitter bound states whose chirality is dependent on both the emission wavelength and spatial positions of quantum dots. For quantum dots fixed at the specific positions of the unit cell, the chirality of the photon-emitter bound states can be switched by shifting the wavelengths of quantum dots from the lower band gap to the higher band gap of the topological lattice. Our work establishes the semiconductor lattice quantum electrodynamics platform as a promising route towards coupled many-body quantum systems in which individual quantum emitters are linked by extended optical modes of lattice structure.}
\end{abstract}

\maketitle

A cavity quantum electrodynamics (QED) system consisting of a single quantum emitter and a single photon is a milestone in the history of modern quantum physics, enabling the measurement and manipulation of individual quantum systems\cite{raimond2001manipulating,reiserer2014cavity}. Implementing cavity QED in solid-state systems, in particular, semiconductors\cite{reithmaier2004strong,lodahl2015interfacing}, endows a variety of advantages, including a miniaturized device footprint for on-chip integration, scalability\cite{uppu2021quantum,liu2024super}, bandgap engineering for long-distance transmission\cite{yu2023telecom}, and mass production and stability for long-time operation\cite{margaria2025efficient}, paving the quantum technology towards practical applications. For instance, Purcell-enhanced single-photon emission\cite{ding2016demand,ding2025high} and entangled photon-pair generation\cite{liu2019solid,liu2025quantum} from semiconductor cavity QED systems have been exploited for photonic quantum computation\cite{wang2017high} and field quantum key distributions\cite{schimpf2021quantum,zhang2025experimental}. Highly efficient spin-photon interfaces based on charged quantum dots (QDs) coupled to semiconductor microcavities have been serving as quantum logic gates\cite{kim2013quantum,sun2016quantum} in the pursuit of multi-photon entanglement \cite{cogan2023deterministic,coste2023high,meng2024deterministic,senellart2026essay} and large-scale quantum networks.

Recently, new developments in solid-state cavity QED have focused on engineering quantum light-matter interaction in previously unexplored physical degrees of freedom. It started with single-photon emission carrying orbital angular momentum (OAM) of light by harnessing the interaction between quantum emitters and whispering gallery modes in microring resonators with angular gratings\cite{chen2021bright,zhao2023high}. The introduction of the metasurface concept in the quantum light-matter interaction\cite{solntsev2021metasurfaces,huang2019monolithic,bao2020demand,wu2022room,li2023arbitrarily} further expands the capability to simultaneously engineer the polarization, directionality, and OAM of single photons emitted by quantum emitters. By fusing the metasurface and microcavity in a single device, Purcell-enhanced single-photon emission with an arbitrarily shaped wavefront has been achieved\cite{ma2026high,li2026metacavity}. It has been very recently demonstrated that more exotic cavity QED phenomena, such as structured quantum light-matter interaction\cite{liu2026structured} and Purcell-enhanced single-photon emission with topologically protected spin texture\cite{ma2025nanophotonic,liu2026chip}, can be observed in Fabry-Perot-type microcavities by taking advantage of the higher-order cavity modes. 

To date, most physical degrees of freedom that can be exploited in a single microcavity have been nearly exhausted. The natural expansion of cavity QED territory is moving from a single resonator to multiple coupled cavities supporting collective and extended photonic modes\cite{hartmann2006strongly,greentree2006quantum,fitzpatrick2017observation}. The band structure, dispersion and topology of the collective photonic modes can be carefully engineered by the underlying lattice geometry, resulting in topologically protected photonic modes in analogy to exotic quantum matter phases in condensed matter physics\cite{lu2014topological,ozawa2019topological,hafezi2013imaging,st2017lasing,pernet2022gap}. The resulting lattice QED systems offer unprecedented ability to control over the spatial extent and symmetry of emitter-associated optical fields, opening routes to investigate topological light-matter interactions\cite{barik2018topological} and light-mediated couplings between distant quantum emitters\cite{bello2019unconventional,de2021light}.

\begin{center}
	\begin{figure*}
		\begin{center}
			\includegraphics[width=\linewidth]{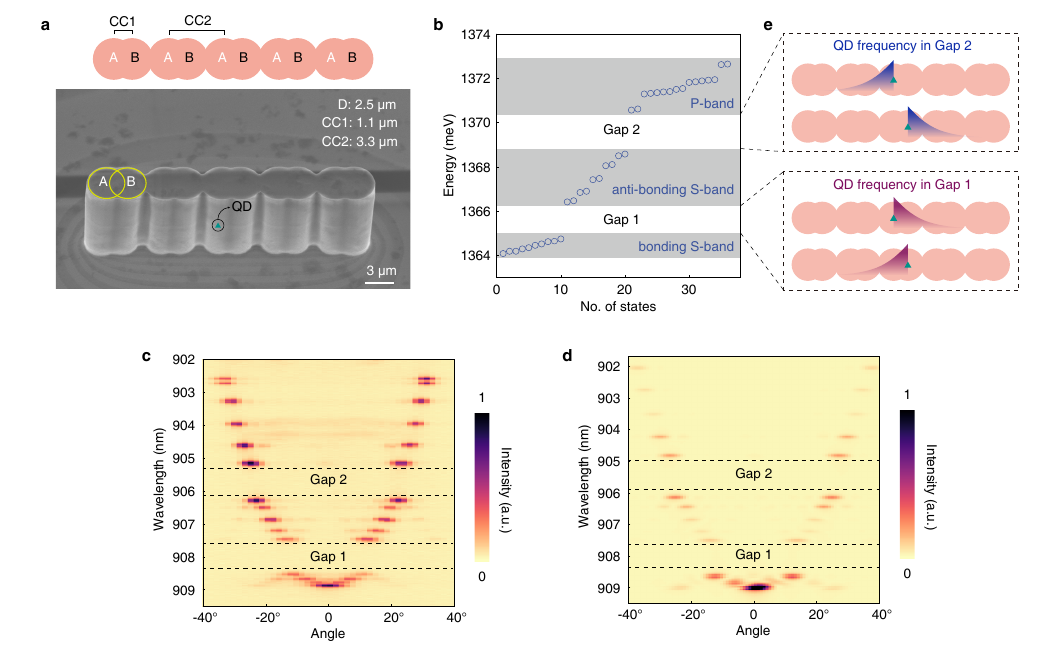}
			\caption{\textbf{Semiconductor lattice QED platform based on an SSH micropillar chain with an embedded QD.}  (a) Scanning electron beam image of an SSH chain of coupled micropillars. Top panel: top view of the one-dimensional SSH chain with two sites per unit cell. A and B denote the sublattice sites; CC1 is the distance between site A and site B in the same unit cell and CC2 is the unit cell period. (b) Calculated band structure of the micropillar chain, showing two band gaps: Gap~1 between the bonding S-band and anti-bonding S-band, and Gap~2 between the anti-bonding S-band and P-band. (c,d) Measured angle-resolved PL spectrum and corresponding simulated spectral map, respectively, revealing the photonic bands and the two intervening band gaps. (e) Schematic of chiral bound states when a single QD is coupled to the SSH micropillar chain, with its transition frequency lying in the band gaps. The localization direction of the emitter-photon bound state is jointly governed by both the QD sublattice position, site A or B of the central unit cell, and its transition frequency, in Gap~1 or Gap~2.}
			\label{fig:Fig1}
		\end{center}
	\end{figure*}
\end{center}

In this work, we experimentally demonstrate a semiconductor lattice QED platform by deterministically coupling a single epitaxial QD to the engineered photonic baths of a one-dimensional (1D) topological lattice composed of coupled nanophotonic micropillars. The band structure of the 1D nanophotonic topological lattice is mapped via angle-resolved spectroscopy, revealing three pass bands with two band gaps in between. While there is no chiral behavior for the QDs spectrally located in the pass bands, we observe position-dependent emitter-photon bound states with directional photonic envelopes inside band gaps, resulting in directional light localization and single-photon emission on a single sublattice. Such directional light localization does not rely on the polarization states of the quantum emitters, and the directionality can be swapped by moving the frequency from one band gap to the other. These results establish an exciting paradigm in which both the quantum emitter and the band structure jointly determine the light distribution in the lattice and therefore engineer the light-matter interaction beyond the conventional single-resonator QED. Our work is expected to stimulate exciting development of many-body quantum optics on photonic chips\cite{noh2017quantum,hartmann2008quantum} and may advance the integrated photonic quantum technology in the multi-emitter regime\cite{wang2020integrated,pelucchi2022potential}.

\section{Chiral bound states in a semiconductor lattice-QED platform}

We experimentally realize a semiconductor lattice QED platform by deterministically coupling a single InAs QD to a Su--Schrieffer--Heeger (SSH) micropillar chain [Fig.~\ref{fig:Fig1}(a)]. The device comprises ten micropillars arranged into five unit cells, each containing sublattice sites A and B. Each pillar has a diameter of 2.5~$\mu$m, with an intracell separation of CC1 = 1.1~$\mu$m and a lattice period of CC2 = 3.3~$\mu$m. These alternating separations produce unequal intracell and intercell hopping amplitudes, denoted $t$ and $t'$, respectively. The chain is etched from a planar microcavity containing a $\lambda$-thick GaAs layer with embedded self-assembled InAs QDs. The cavity is enclosed by 20 top and 30 bottom AlGaAs/GaAs distributed Bragg reflector (DBR) pairs (see Methods and Extended Data Fig.~\ref{fig:FigE1}).

The resulting photonic band structure reflects both the transverse confinement within individual micropillars and the alternating couplings along the chain. The confined S and P modes of individual pillar\cite{liu2021dual} hybridize into collective bands, yielding bonding and antibonding S bands and a higher-energy P-derived band [Fig.~\ref{fig:Fig1}(b)]. Two gaps consequently emerge from distinct mechanisms. Within the S-derived sector, SSH dimerization opens Gap~1 between the bonding and antibonding bands. At higher energies, the separation between the S and P orbital families produces Gap~2 between the antibonding S- and P-derived bands.

To describe the dimerization-induced splitting, we model the S-derived sector using the single-orbital SSH Hamiltonian
\begin{equation}
\hat{H}=\sum_j\left(t\,\hat{a}_j^\dagger\hat{b}_j+t'\,\hat{a}_{j+1}^\dagger\hat{b}_j+\mathrm{h.c.}\right),
\end{equation}
where $\hat{a}_j$ and $\hat{b}_j$ annihilate photons in the S modes at sites A and B of unit cell $j$, respectively. With energies referenced to the uncoupled S mode and the lattice period set to unity, the bulk dispersion is
\begin{equation}
E_{\pm}(k)=\pm\left|t+t'e^{-ik}\right|
=\pm\sqrt{t^2+t'^2+2tt'\cos k}.
\end{equation}
The two branches correspond to the bonding and antibonding S bands, giving Gap~1 a width of $\Delta=2|t-t'|$.

The same coupling ratio also determines the topology of these bands. This topology is characterized by the winding of $\phi(k)=\arg[t+t'e^{-ik}]$ across the Brillouin zone\cite{delplace2011zak},
\begin{equation}
\mathcal{W}=\frac{1}{2\pi}\int_{\mathrm{BZ}}\frac{\partial\phi(k)}{\partial k}\,dk.
\end{equation}
For $t<t'$, the chain is topologically nontrivial, with $|\mathcal{W}|=1$, and supports edge states in Gap~1\cite{ryu2002topological}. Our device has stronger intracell coupling, $t>t'$, placing the bare chain in the trivial regime with $\mathcal{W}=0$. Consequently, no intrinsic edge state occurs in Gap~1.

To verify the designed band structure, we perform angle-resolved photoluminescence (PL) measurements under above-band excitation with a 785~nm continuous-wave laser above the saturation power (see Extended Data Fig.~\ref{fig:FigE2}). The measured spectrum [Fig.~\ref{fig:Fig1}(c)] resolves all three bands and both gaps, in excellent agreement with the simulations [Fig.~\ref{fig:Fig1}(d)]. These gaps provide two distinct spectral windows for investigating QD coupling to evanescent lattice fields.

Within these gaps, a QD can hybridize with the photonic bath to form an emitter--photon bound state. Because propagation through the lattice is suppressed, the photonic component forms a localized evanescent envelope. The bound-state energy is determined self-consistently by the emitter self-energy, while the envelope follows the bath Green function evaluated at that energy~\cite{calajo2016atom,shi2016bound,bello2019unconventional}.

In Gap~1, the envelope of the optical field inherits the sublattice phase structure of the SSH Bloch modes and becomes localized predominantly on one side of the emitter~\cite{bello2019unconventional,kim2021quantum}. Near the gap center, we can understand this behaviour by treating the QD as an effective boundary between two semi-chains. The emitter sublattice determines which semi-chain acquires a topological termination and supports an edge-state-like envelope, while the opposite side remains weakly populated. This picture connects the chirality in Gap~1 to the dimerized coupling within the S-derived bands. Gap~2, however, lies between the antibonding S- and P-derived bands, so its bound state involves evanescent contributions from different orbital families. The different parities of the S- and P-like modes can modify the relative coupling phases of these contributions~\cite{li2016physics}. This provides a possible mechanism for the reversal of chirality between the two gaps.

The resulting localization patterns of the emitter-photon bound states depend on both the QD's position in the sublattice and the employed photonic band gap, as illustrated in Fig.~\ref{fig:Fig1}(e). For a QD at site A of the central unit cell, the envelope extends predominantly to the right direction in Gap~1 and to the left direction in Gap~2. Coupling to site B reverses these directionalities in both gaps. Thus, QD's position and band gap selection provide complementary control over emitter-photon bound-state chirality. For comparison, QDs spectrally within the pass bands examined here exhibit emission profiles that follow the mirror-symmetric cavity modes (see Extended Data Fig.~\ref{fig:FigE3}).

\begin{center}
	\begin{figure*}
		\begin{center}
			\includegraphics[width=\linewidth]{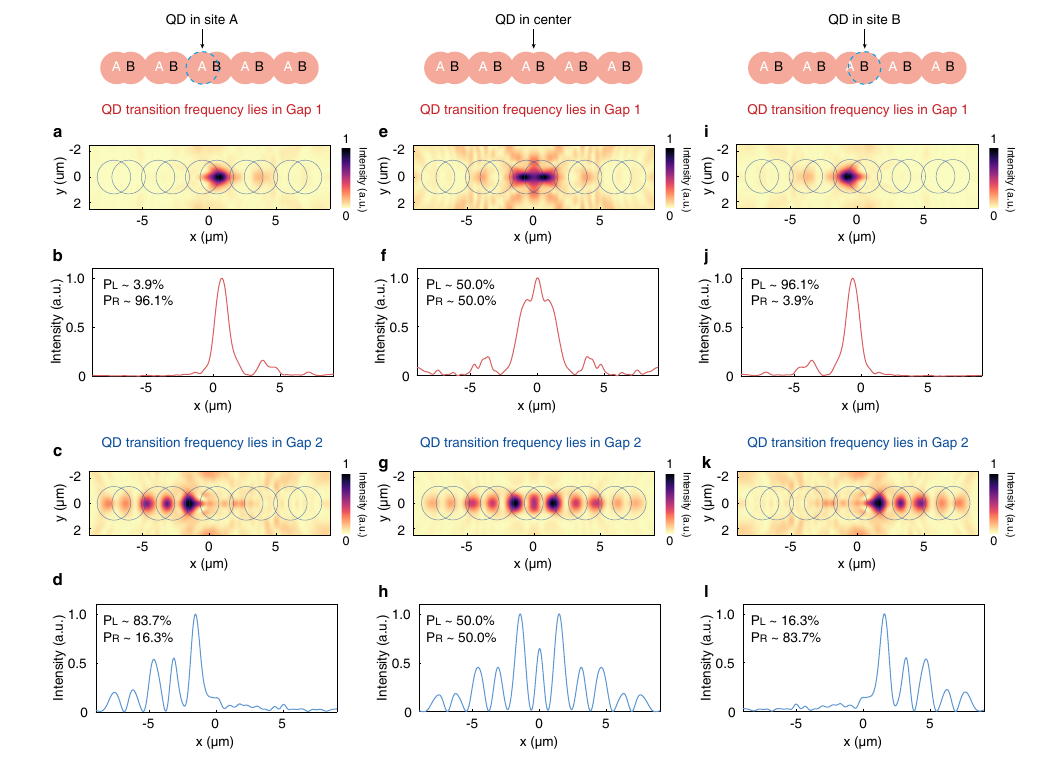}
			\caption{\textbf{Simulated QD-induced chiral bound states in a one-dimensional SSH micropillar chain.}  (a-d) Simulated real-space intensity distributions and corresponding $x$-axis profiles for a QD located at site~A of the central unit cell. When the QD transition frequency lies in Gap~1 (a,b), the emitter-photon bound-state envelope is preferentially localized on the right side of the QD, with normalized integrated intensities $\mathrm{P}_{\mathrm{L}}=3.9\%$ and $\mathrm{P}_{\mathrm{R}}=96.1\%$. When the transition frequency lies in Gap~2 (c,d), the spatial asymmetry is reversed and the envelope is preferentially localized on the left side, with $\mathrm{P}_{\mathrm{L}}=83.7\%$ and $\mathrm{P}_{\mathrm{R}}=16.3\%$. (e-h) Symmetry control for a QD located at the geometric center of the chain. The simulated intensity maps and $x$-axis profiles are mirror symmetric for both Gap~1 (e,f) and Gap~2 (g,h). (i-l) Corresponding simulations for a QD located at site B of the central unit cell. The localization direction is opposite to that for site A: in Gap~1, $\mathrm{P}_{\mathrm{L}}=96.1\%$ and $\mathrm{P}_{\mathrm{R}}=3.9\%$ (i,j), whereas in Gap~2, $\mathrm{P}_{\mathrm{L}}=16.3\%$ and $\mathrm{P}_{\mathrm{R}}=83.7\%$ (k,l).}
			\label{fig:Fig2}
		\end{center}
	\end{figure*}
\end{center}

\section{Numerical simulation of QD-induced chiral bound states}

Having established the sublattice- and gap-dependent switching rule in Section I, we next examine its real-space manifestation in the finite SSH micropillar chain by using three-dimensional finite-difference time-domain (FDTD) simulations of the emission from a QD coupled to the SSH micropillar chain (see Methods). The QD is placed at site A, site B, or at the geometric center of the chain, with transition frequencies lying in either Gap~1 or Gap~2. To quantify the left-right asymmetry, we integrate the calculated intensity on the two sides of the QD position and obtain the normalized left- and right-side intensities $\mathrm{P}_{\mathrm{L}}$ and $\mathrm{P}_{\mathrm{R}}$, respectively.

\begin{center}
	\begin{figure*}
		\begin{center}
			\includegraphics[width=\linewidth]{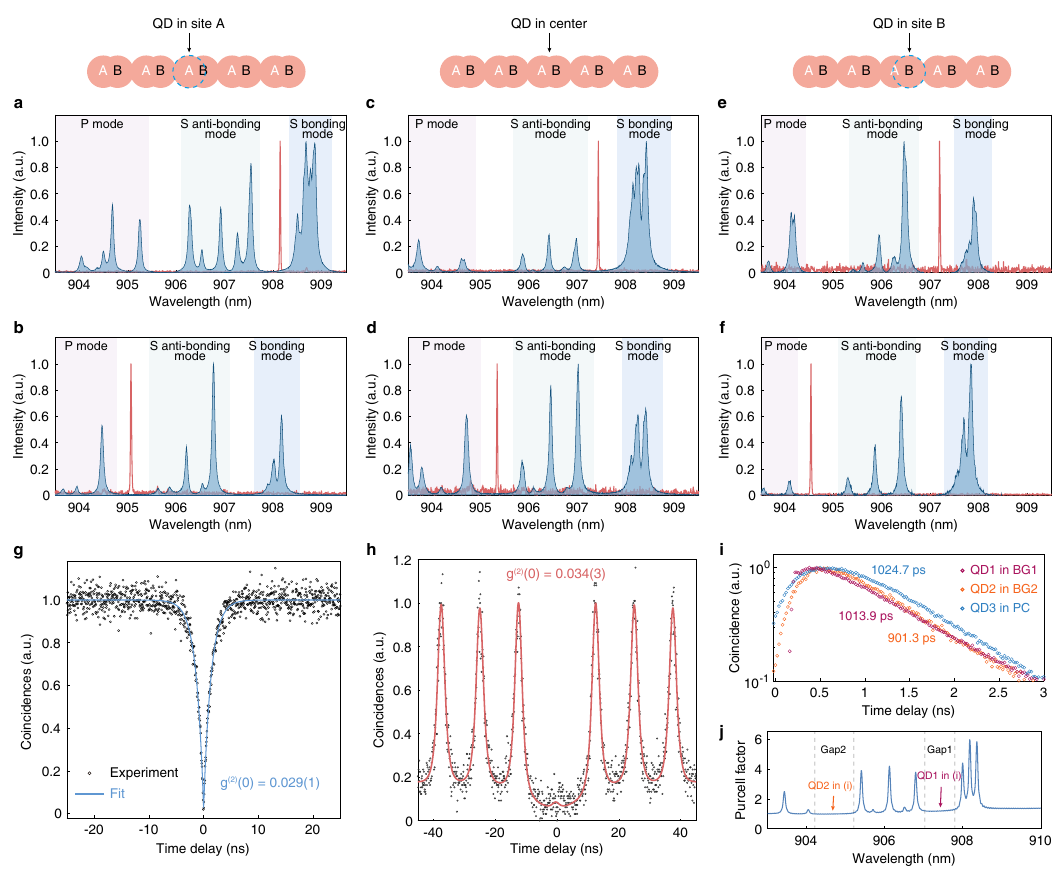}
			\caption{\textbf{Spectra and photon correlation measurements for QDs coupled to the band gaps of the one-dimensional SSH micropillar chain.}  (a,c,e) PL spectra of devices with a QD at site A (a), the center (c) and site B (e) of the central unit cell, with its transition frequency in the band Gap~1, respectively. The QD is excited by a 785~nm continuous-wave laser well below the saturation power. (b,d,f) PL spectra of devices with a QD at site A (b), the center (d) and site B (f) of the central unit cell, with its transition frequency in the band Gap~2, respectively. (g,h) Coincidence histograms of the Hanbury-Brown-Twiss interference for the photons emitted from the QD whose transition is identified in (a), by using continuous-wave (g) and pulsed excitation, yielding $g^{(2)}(0)$ = 0.029(1) and $g^{(2)}(0)$ = 0.034(3), respectively. (i) Lifetimes of the QDs with their transition frequency in band Gap~1 and band Gap~2. PC: planar cavity. BG: band gap. (j) Numerical simulation of the Purcell factor of the QD coupled to the one-dimensional SSH micropillar chain. In (i), no enhancement of the spontaneous emission rate of the QD in band gap is observed compared with the QDs in a planar cavity, which is consistent with the calculated Purcell factor presented in (j).}
			\label{fig:Fig3}
		\end{center}
	\end{figure*}
\end{center}

We first consider a QD located at the center of the site A micropillar [Fig.~\ref{fig:Fig2}(a-d)]. When the QD transition frequency lies in Gap~1, the calculated intensity distribution is strongly asymmetric, with the photonic component preferentially localized on the right side of the source [Fig.~\ref{fig:Fig2}(a)]. The corresponding intensity profile integrated along the y-axis [Fig.~\ref{fig:Fig2}(b)] indicates that approximately 96.1\% of the photons localized on the right side of the QD and only 3.9\% on the left, evidencing pronounced unidirectionality. In contrast, tuning the QD transition into Gap~2 reverses the spatial asymmetry: the emitter-photon bound-state envelope becomes predominantly localized on the left side, with the majority of photons ($\sim$83.7\%) distributed on the left of the QD [Fig.~\ref{fig:Fig2}(c,d)].

The sublattice position provides an independent switching
degree of freedom to control the photon localization direction. Changing the position of the simulated QD source from site A to site B reverses the left-right asymmetry in both gaps, as shown in Fig.~\ref{fig:Fig2}(i-l). For the site-B configuration, the calculated power ratios are \((\mathrm{P}_{\mathrm{L}},\mathrm{P}_{\mathrm{R}})=(96.1\%,3.9\%)\) in Gap~1 and
\((16.3\%,83.7\%)\) in Gap~2, respectively. The complete set of simulations therefore follows a closed sublattice- and frequency-dependent switching rule: exchanging either the QD sublattice position or the band gap reverses the photon localization directionality.

As a symmetry control, we place the QD at the geometric center of the micropillar chain. In this configuration, the calculated intensity distributions and their corresponding x-direction profiles are mirror symmetric for both Gap~1 and Gap~2, as presented in Fig.~\ref{fig:Fig2}(e-h). 

\begin{center}
	\begin{figure*}
		\begin{center}
			\includegraphics[width=\linewidth]{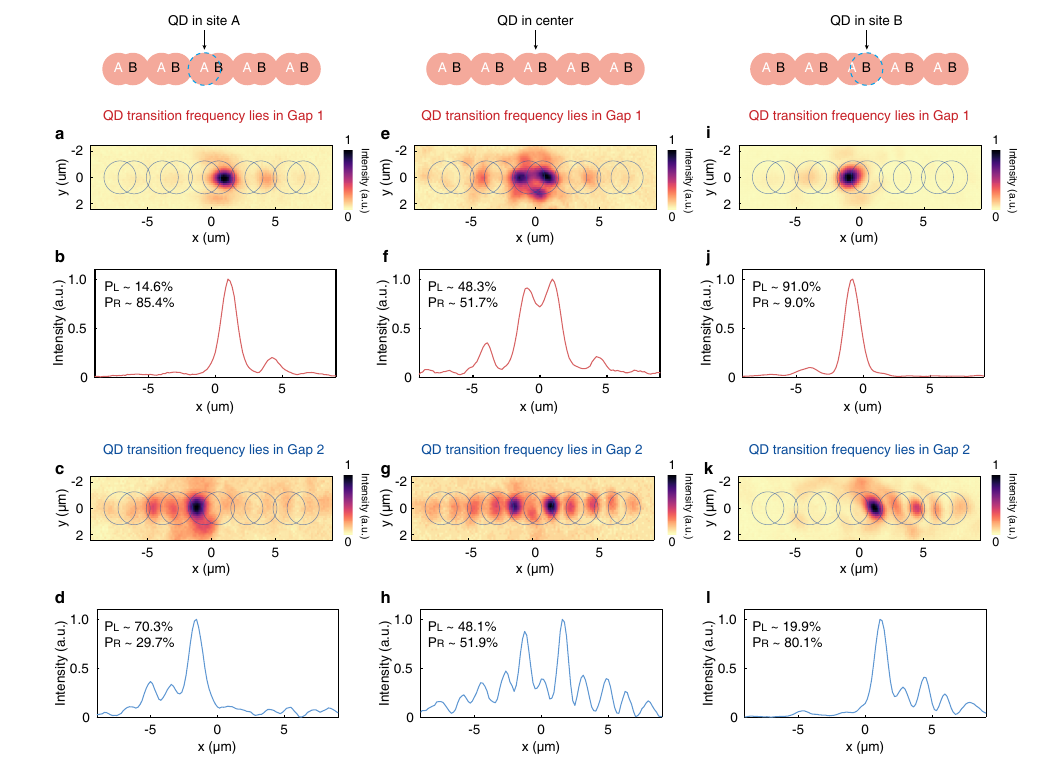}
			\caption{\textbf{Experimental verification of emitter-photon chiral bound states at the single-photon level in a one-dimensional SSH micropillar chain.}  (a-d) Real-space PL profiles for a QD located at site A of the central unit cell. For a QD transition in Gap~1, the PL profile associated with the bound state is preferentially localized on the right side (a,b), with normalized integrated intensities $\mathrm{P}_{\mathrm{L}}=14.6\%$ and $\mathrm{P}_{\mathrm{R}}=85.4\%$. For a transition in Gap~2, the spatial asymmetry reverses to the left (c,d), with $\mathrm{P}_{\mathrm{L}}=70.3\%$ and $\mathrm{P}_{\mathrm{R}}=29.7\%$. (e-h) Symmetric bound states for a QD at the geometric center of the chain. The spatial images (e,g) and corresponding profiles (f,h) exhibit nearly mirror symmetry in both Gap~1 ($\mathrm{P}_{\mathrm{L}}/\mathrm{P}_{\mathrm{R}}=48.3\%/51.7\%$) and Gap~2 ($\mathrm{P}_{\mathrm{L}}/\mathrm{P}_{\mathrm{R}}=48.1\%/51.9\%$), with no chiral bound-state envelope resolved. (i-l) Real-space PL profiles for a QD located at site B of the central unit cell. The localization direction is reversed relative to the site-A configuration: $\mathrm{P}_{\mathrm{L}}=91.0\%$ and $\mathrm{P}_{\mathrm{R}}=9.0\%$ in Gap~1 (i,j), whereas $\mathrm{P}_{\mathrm{L}}=19.9\%$ and $\mathrm{P}_{\mathrm{R}}=80.1\%$ in Gap~2 (k,l).}
			\label{fig:Fig4}
		\end{center}
	\end{figure*}
\end{center}

\section{Experimental demonstration of QD-induced chiral bound states}

We next test experimentally whether a deterministically positioned QD generates the predicted chiral in-gap bound-state envelope. We fabricate three types of QD-coupled SSH micropillar chains, in which a single InAs QD is deterministically positioned at the center of site A of the central unit cell, at the geometric center of the chain, and at the center of site B of the central unit cell, respectively. Deterministic coupling is achieved using the hyperspectral fluorescence imaging technique we developed previously\cite{liu2024super} (see Methods). 

We first measure the confocal PL spectra of the QD coupled to the band gaps of the micropillar chain by using a 785~nm continuous-wave laser well below the saturation power, resolving the single QD emission lines. Fig.~\ref{fig:Fig3}(a-f) presents the PL spectra for QDs located at different positions of the micropillar chain, with their transition frequencies aligned within the band gaps of the SSH lattice. In each case, sharp exciton lines originating from individual QDs are observed within Gap~1, or Gap~2, confirming efficient coupling of the QDs to the targeted spectral regions. To verify the single-photon nature of the collected photoluminescence associated with the QD-induced bound state, we performed a Hanbury-Brown-Twiss interference measurement on the QD coupled to Gap~1 in the site-A device [Fig.~\ref{fig:Fig3}(a)] as a representative example. The measured coincidence histograms [Fig.~\ref{fig:Fig3}(g,h)] yield $g^{(2)}(0)$ = 0.029(1) under continuous-wave excitation and $g^{(2)}(0)$ = 0.034(3) under plused excitations. Time-resolved measurements under quasi-resonant excitation reveal similar lifetimes for QDs emitting within the band gaps and a reference QD in a planar cavity [Fig.~\ref{fig:Fig3}(i)]. The absence of appreciable spontaneous-emission enhancement agrees with the calculated Purcell factor presented in Fig.~\ref{fig:Fig3}(j), which remains close to unity within the band gaps.

We then spatially resolve the photonic envelopes of the QD-induced chiral bound states. Fig.~\ref{fig:Fig4} presents the real-space intensity distributions of these emitter-photon bound states for the three different QD positions, directly visualizing the chiral characteristics. For a QD located at the center of the site-A pillar, the Gap-1-coupling configuration exhibits a strongly right-localized photonic envelope, with integrated left- and right-side PL intensities of $\mathrm{P}_{\mathrm{L}}$ = 14.6\% and $\mathrm{P}_{\mathrm{R}}$ = 85.4\%, respectively [Fig.~\ref{fig:Fig4}(a,b)]. When the QD transition is instead located in Gap~2, the asymmetry reverses, yielding $\mathrm{P}_{\mathrm{L}}$ = 70.3\% and
$\mathrm{P}_{\mathrm{R}}$ = 29.7\% [Fig.~\ref{fig:Fig4}(c,d)]. Exchanging the QD sublattice from site A to site B reverses the localization direction in both gaps. For the site-B devices, the Gap-1 and Gap-2 configurations yield ($\mathrm{P}_{\mathrm{L}}$, $\mathrm{P}_{\mathrm{R}}$) = (91.0\%, 9.0\%) [Fig.~\ref{fig:Fig4}(i,j)] and (19.9\%, 80.1\%) [Fig.~\ref{fig:Fig4}(k,l)], respectively. The observed reversal on changing either the QD sublattice or the band gap reproduces the switching rule obtained from the FDTD simulations in Fig.~\ref{fig:Fig2}. In contrast, for a QD positioned at the center of the micropillar chain [Fig.~\ref{fig:Fig4}(e-h)], the emission remains nearly symmetric along the x-axis, with left/right intensity ratios of ($\mathrm{P}_{\mathrm{L}}$, $\mathrm{P}_{\mathrm{R}}$) = (48.3\%, 51.7\%) for Gap~1 and ($\mathrm{P}_{\mathrm{L}}$, $\mathrm{P}_{\mathrm{R}}$) = (48.1\%, 51.9\%) for Gap~2. This confirms that no chiral bound state is formed in this symmetric configuration. 

We note that the experimentally measured directionality shows slight deviations from the numerical predictions in Fig.~\ref{fig:Fig2}. These deviations are primarily attributed to the positioning accuracy of the QD within the target micropillar site. As shown in Extended Data Fig.~\ref{fig:FigE4}, lateral displacement of the QD along the $x$ direction generally reduces the left/right localization contrast of the induced bound states. The chirality in Gap~1 remains highly robust over the considered displacement range, whereas the chirality in Gap~2 is more sensitive to the QD position and shows a larger variation in the left/right localization contrast. Additional discrepancies may originate from background and detector noise in the single-photon real-space images, where the signal is relatively weak. Taken together with the single-photon purity measurement, these results provide direct evidence for QD-induced chiral bound states at the single-photon level, whose photonic envelopes can be controllably localized on either side of the emitter through its sublattice position and transition frequency.

\section{Conclusion}

We have established a semiconductor lattice QED platform by deterministically coupling epitaxial QDs to the structured photonic bath of one-dimensional SSH micropillar lattices. The engineered lattice supports three pass bands separated by two band gaps. QD transitions within either gap give rise to chiral emitter-photon bound states whose photonic envelopes are preferentially localized on one side of the emitter. The localization direction is controlled by both the QD sublattice position and the band gap containing its transition. This spatial chirality arises from sublattice-selective coupling to the SSH photonic bath, without requiring polarization-selective spin-momentum locking\cite{barik2018topological,jalali2020chiral}. Our results extend semiconductor cavity QED from an isolated resonator mode to a collective photonic environment, where the lattice band structure provides additional control over the spatial character of light-matter interactions. By combining deterministic QD placement with spectral and spatial control of emitter-photon bound states, the monolithic platform offers a scalable route towards multi-emitter semiconductor lattice QED. Lattice-mediated interactions between QDs could enable the exploration of collective emitter states\cite{sheremet2023waveguide,bello2019unconventional} and many-body quantum optics on chip\cite{noh2017quantum,hartmann2008quantum}.

\vspace{0.8em}\noindent  \textbf{Data availability}

\noindent{The data that support the findings of this study are available within the paper and the Extended Data. Other relevant data are available from the corresponding authors on reasonable request.}

\vspace{0.8em}\noindent  \textbf{Acknowledgements}

\noindent{This research was supported by the National Natural Science Foundation of China (62035017, 12361141824, 12304409, 12574404, 92576209, U25D9003, 12494601); the Quantum Science and Technology–National Science and Technology Major Project (2025ZD0300900, 2025ZD0300902); the Natural Science Foundation of Guangdong Province (2023B1515120070, 2026B1515020078); the Guangdong Provincial Quantum Science Strategic Initiative (GDZX2306003, GDZX2503004); the Innovation Program for Quantum Science and Technology (2021ZD0300801); the National Postdoctoral Program for Innovative Talents (BX2026180); China Postdoctoral Science Foundation (2025M780808) and the National Super-Computer Center in Guangzhou.}

\vspace{0.8em}\noindent  \textbf{Author Contributions}

\noindent J.~L. conceived the project; S.~F.~L., D.~L., H.~Q.~L., and Y.~Y. designed the epitaxial structure; H.~Q.~L., S.~H.~S., S.~Z.~T., X.~B.~S. and H.~Q.~N. grew the quantum dot wafers; J.~T.~M., S.~F.~L., and W.~J.~L. developed the theoretical model and designed the devices; D.~L., and S.~F.~L. fabricated the devices; J.~T.~M. and S.~F.~L. built the setup and performed the optical measurements;  J.~T.~M. and J.~L. analyzed the data; J.~L. and J.~T.~M. prepared the manuscript with inputs from all authors, Z.~C.~N. Y.~L.~C and J.~L. supervised the project.

\vspace{0.8em}\noindent  \textbf{Conflict of Interest}

\noindent The authors declare no conflict of interest.

\section{methods}
\noindent \textbf{Fabrication process:}
{The QD-coupled SSH micropillar chains are fabricated through the process illustrated in Extended Data Fig.~\ref{fig:FigE1}. First, a planar semiconductor DBR microcavity is grown on a GaAs (100) substrate using solid molecular beam epitaxy (MBE) (Fig.~\ref{fig:FigE1}(a)). The DBR structure consists of 20 and 30 pairs of top and bottom AlGaAs/GaAs DBRs, respectively, with a $\lambda$-thick GaAs film embedded with InAs QDs at the center of the cavity layer. Next, a set of metallic alignment markers are fabricated on the wafer for deterministic QD positioning. A PMMA resist layer is spin-coated and patterned by electron-beam lithography (EBL), followed by Au deposition and a standard lift-off process to form the marker array (see details in Fig.~\ref{fig:FigE1}(b-d)). The positions of individual QDs are then determined with respect to the Au markers using a wide-field hyperspectral fluorescence imaging technique\cite{liu2024super}, as shown in Fig.~\ref{fig:FigE1}(e). By resolving the emission wavelengths of individual QDs and their spatial coordinates relative to the metallic markers, this technique provides the essential information for designing the aligned EBL layout and for the subsequent deterministic fabrication of QD-coupled micropillar chains. Finally, one-dimensional SSH micropillar chains are deterministically fabricated with respect to the selected QD positions (Fig.~\ref{fig:FigE1}(f)). An aligned EBL step is performed to define the SSH lattice pattern according to the measured QD coordinates. The pattern is subsequently transferred into the planar DBR microcavity by inductively coupled plasma reactive-ion etching (ICP-RIE), yielding coupled micropillar chains with alternating intra-cell and inter-cell distances.
}

\vspace{0.8em}\noindent \textbf{Optical measurements:}
{The schematic of the setups for optical characterization is presented in Extended Data Fig.~\ref{fig:FigE2}. The sample, consisting of semiconductor QDs deterministically coupled to topological SSH micropillar chains, is mounted on a three-axis nanopositioning stage inside a closed-cycle cryostat operated at a base temperature of $\sim$4~K. The QDs are excited using either a 785~nm continuous-wave (CW) laser or a pulsed laser. The excitation laser is directed to the sample through a long-pass dichroic mirror and focused onto the micropillar chain by a $\times$50 near-Infrared objective with a numerical aperture of 0.65. The same objective is used to collect the emitted photons from the QD-coupled SSH lattice. The collected photoluminescence is spectrally filtered to suppress the residual excitation laser and background emission, and then directed to different detection paths using beamsplitters. For real-space imaging of the bound-state photonic envelopes, the signal is sent to an electron-multiplying charge-coupled device (EMCCD) camera. The spatial photoluminescence images are used to extract the PL intensity distributions along the SSH chain and to quantify the left-right directional contrast of the localized photons. For spectral characterization, the collected signal is coupled to the CCD (charge-coupled device) of a spectrometer, allowing us to resolve the QD transition lines, the photonic pass bands, and the band gaps of the SSH micropillar lattice. Besides, angle-resolved spectroscopy can be performed by flipping Lens 1 into the collection path to image the Fourier plane of the objective onto the entrance slit of the spectrometer. This configuration allowed us to map the momentum-resolved photoluminescence from the SSH micropillar chains and to reconstruct the band structure of the one-dimensional photonic lattice. For single-photon characterization, the collected PL from an individual QD is coupled into a fiber-based detection path and sent to avalanche photodiodes (APDs) for lifetime measurements and Hanbury-Brown-Twiss (HBT) measurements.
}

\vspace{0.8em}\noindent \textbf{Numerical simulations:}
{The eigenfrequencies and field profiles of the bare coupled-micropillar chains are obtained using finite-difference eigenmode (FDE) calculations. The simulated structures follow the designed micropillar geometry, including the pillar diameter and alternating intra-cell and inter-cell separations of the SSH lattice. The material parameters are chosen according to the designed GaAs/AlGaAs microcavity structure, and open boundaries are implemented using perfectly matched layers. The resulting discrete resonances are classified according to their spatial field profiles into bonding S, anti-bonding S, and P-derived bands, from which the two band gaps shown in Fig.~\ref{fig:Fig1}(b) are identified. Representative electric-field intensity profiles of selected eigenmodes are shown in Extended data Fig.~\ref{fig:FigE3}(a).

The QD-induced bound states were simulated using full-wave three-dimensional finite-difference time-domain calculations for the same micropillar chain geometry. The QD is represented by a point electric dipole source embedded in the GaAs cavity layer. For the simulations in Fig.~\ref{fig:Fig2}, the dipole is placed at different positions within the unit cell, including sublattice site A, the geometric center, and sublattice site B in the central region of the SSH chain. The source frequency is chosen within either Gap~1 or Gap~2. The real-space intensity profiles are obtained from the calculated electric-field intensity distribution on the detection plane. The displayed real-space maps represent spatial signatures of the photonic component of the QD-induced bound states. To quantify their left-right asymmetry, the intensity is integrated over two spatial regions on the left and right sides of the QD position, yielding $P_L$ and $P_R$, respectively. The simulated images and extracted power ratios are used to analyze the sublattice- and gap-dependent chirality of the QD-induced bound states shown in Fig.~\ref{fig:Fig2}.
}

\clearpage
\newpage
\onecolumngrid \bigskip

\begin{center} {{\bf \large EXTENDED DATA}}\end{center}

\setcounter{figure}{0}
\makeatletter
\renewcommand{\thefigure}{E\@arabic\c@figure}

\begin{center}
	\begin{figure}[!h]
		\includegraphics[width=1\linewidth]{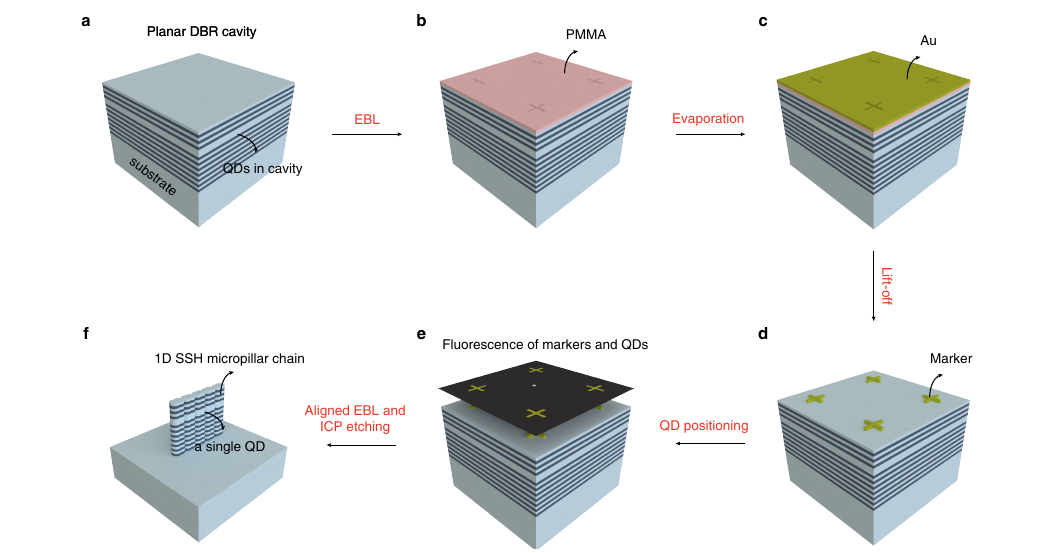}
		\caption{\textbf{Fabrication process of the QD-coupled SSH micropillar chains.} (a) Planar semiconductor DBR microcavity with self-assembled QDs embedded in the cavity layer. (b) A PMMA resist layer is spin-coated and patterned by electron-beam lithography (EBL) to define alignment markers. (c) Au is deposited by electron-beam evaporation. (d) Au alignment markers are formed after the lift-off process. (e) The positions of individual QDs are determined relative to the Au markers using wide-field fluorescence imaging. (f) Deterministic fabrication of a one-dimensional SSH micropillar chain coupled to a selected single QD by aligned EBL followed by inductively coupled plasma dry etching.}
		\label{fig:FigE1}
	\end{figure}
\end{center}

\newpage

\begin{center}
	\begin{figure}[!h]
		\includegraphics[width=1\linewidth]{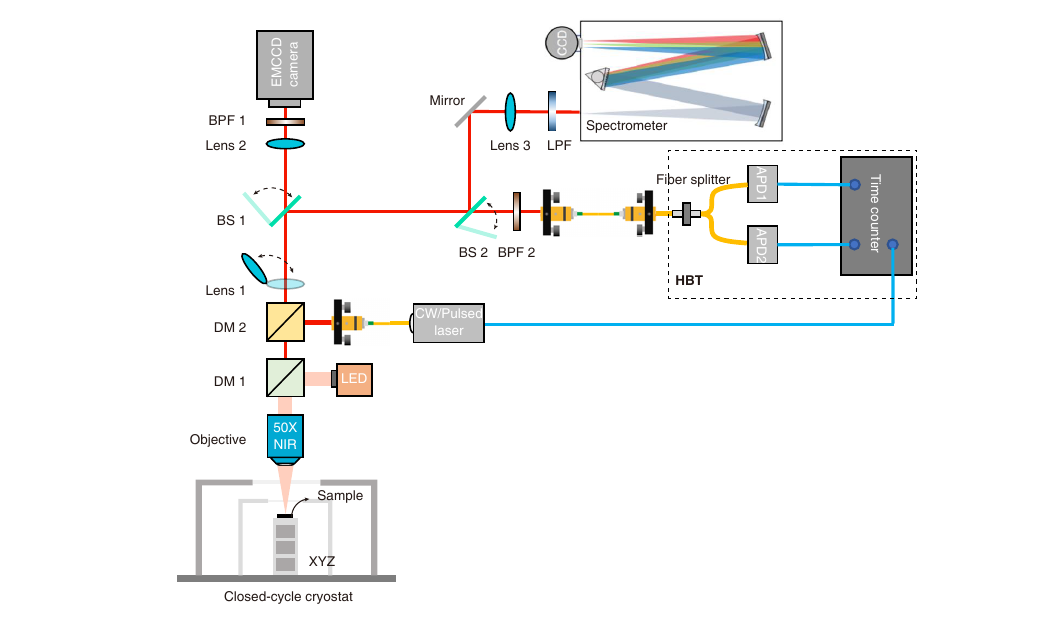}
		\caption{\textbf{Schematic of the setup for optical characterization.} The sample, consisting of QDs coupled to topological SSH micropillar chains, is mounted in a closed-cycle cryostat at a base temperature of $\sim$4~K. The QDs are excited using either a 785~nm continuous-wave (CW) laser or a pulsed laser. The collected out-of-plane PL is directed through a $\times$50 near-Infrared objective with a numerical aperture of 0.65 and sent to an electron-multiplying charge-coupled device (EMCCD) camera for real-space imaging, to a spectrometer for spectral analysis, or to a fiber-coupled detection path for lifetime measurements and Hanbury-Brown-Twiss (HBT) measurements. Lens 1 can be flipped into the collection path to image the Fourier plane, enabling angle-resolved spectroscopy. DM1: 650 nm long-pass dichroic mirror, DM2: 805 nm long-pass dichroic mirror, BPF: band-pass filter, BS: beamsplitter, LPF: long-pass filter.}
		\label{fig:FigE2}
	\end{figure}
\end{center}

\newpage

\begin{center}
	\begin{figure}[!h]
		\includegraphics[width=1\linewidth]{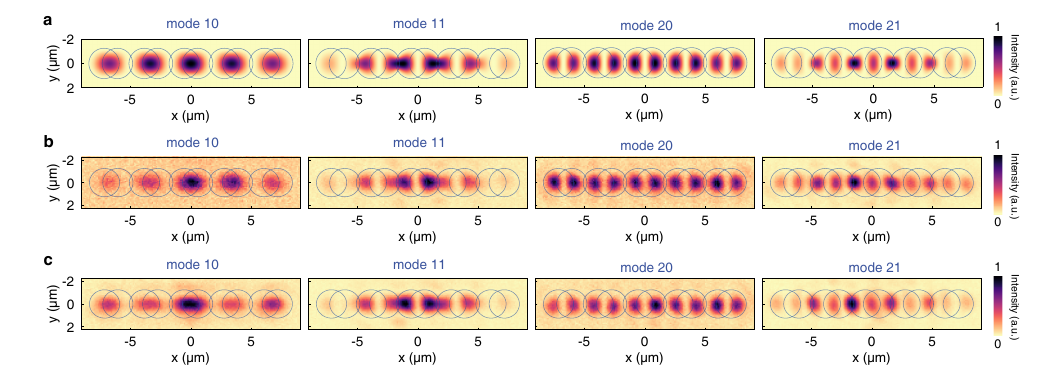}
		\caption{\textbf{Quantum emission with spatial symmetry when QD is coupled to the pass-band modes.} (a) Simulated field intensity distribution of specific modes (mode 10, 11, 20 and 21) at the band edges, showing their symmetry characteristics along the x-axis. (b,c) Measured single-photon emission intensity distributions for a single QD located at site A (b) or site B (c) of the central unit cell, when its transition is resonant with the pass-band mode 10, 11, 20 and 21, respectively. These symmetric profiles serve as a reference for identifying the emergence of chiral bound states when the QD couples to the topological band gaps.}
		\label{fig:FigE3}
	\end{figure}
\end{center}

\newpage

\begin{center}
	\begin{figure}[!h]
		\includegraphics[width=1\linewidth]{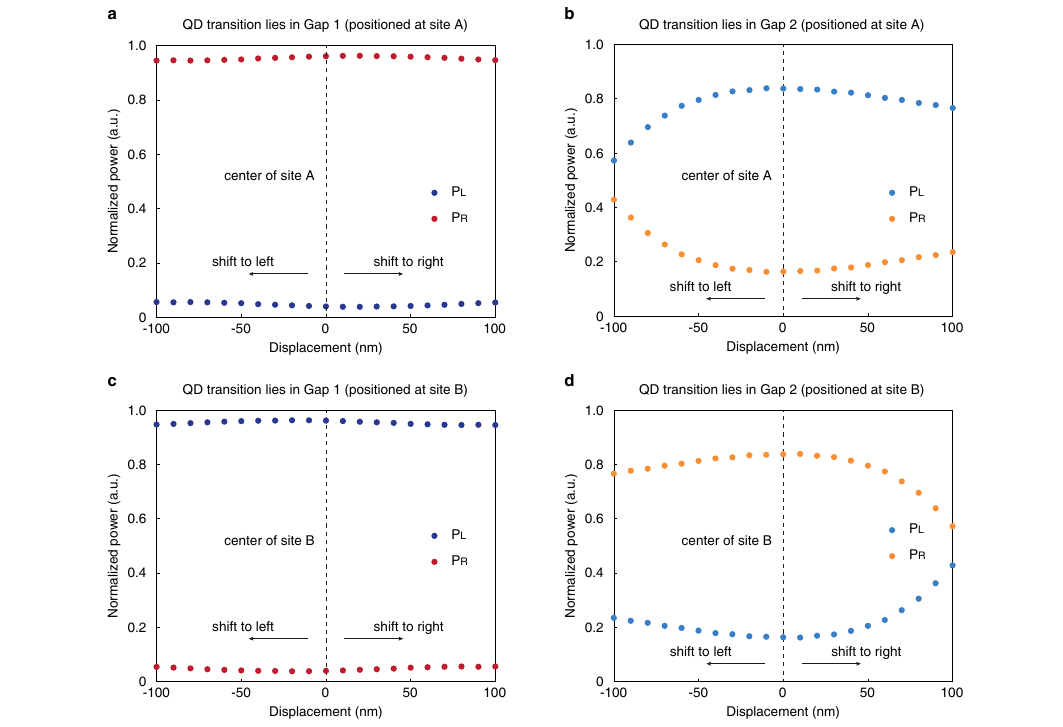}
		\caption{\textbf{Influence of QD positioning uncertainty on the spatial asymmetry of QD-induced chiral bound states.} Simulated normalized integrated intensity on the left and right sides of the SSH micropillar chain, $\mathrm{P}_{\mathrm{L}}$ and $\mathrm{P}_{\mathrm{R}}$, respectively, as a function of the lateral displacement of the QD from the center of site A of the central unit cell along the x direction. The QD displacement is varied from -100~nm (left) to +100 ~nm (right) considering the possible positioning errors of the QD. (a) For a QD transition that lies in Gap~1, the chiral bound-state envelope remains preferentially localized on the right side of the QD, and the left-right localization contrast remains nearly unchanged over the considered displacement range. (b) For a QD transition in Gap~2, the left/right localization varies continuously with the QD displacement. (c,d) Corresponding results for a QD positioned near the center of site~B. Both the preferred localization side and its displacement dependence are reversed relative to the site-A configuration.}
		\label{fig:FigE4}
	\end{figure}
\end{center}

\end{document}